\documentclass[journal]{IEEEtran}
\usepackage{amsmath,amssymb}
\usepackage{cite}
\usepackage{microtype}
\usepackage[hidelinks,bookmarksnumbered=true]{hyperref}
\hypersetup{
  pdftitle={Exponential Decay of Block Success for Polynomial Decoders over Finite Fields},
  pdfauthor={Teng Lu, Xuan He, Xiaohu Tang}}
\newtheorem{theorem}{Theorem}
\newtheorem{lemma}[theorem]{Lemma}
\newtheorem{corollary}[theorem]{Corollary}
\newtheorem{proposition}[theorem]{Proposition}
\newtheorem{example}[theorem]{Example}
\newtheorem{remark}[theorem]{Remark}
\newcommand{\F}{\mathbb F_q}
\newcommand{\Fb}{\mathbb F_2}
\newcommand{\PS}{P_{\mathrm{succ}}}
\newcommand{\A}{A_q}
\newcommand{\B}{B_q}
\newcommand{\NC}{\mathrm{NC}^0[\oplus]}
\newcommand{\E}{\mathbb E}
\newcommand{\wt}{\operatorname{wt}}
\newcommand{\inds}{\{0,\ldots,q-1\}}
\newcommand{\DKL}{D_{\mathrm{KL}}}

\newcommand{\papertitle}{Exponential Decay of Block Success for\\
  Polynomial Decoders over Finite Fields}
\title{\papertitle}
\newcommand{\paperauthors}{Teng~Lu, Xuan~He, and Xiaohu~Tang}
\author{\paperauthors%
\thanks{Teng~Lu is with the School of Computer Science and Engineering, Guangdong Key Laboratory of Information Security Technology, Sun Yat-sen University, Guangzhou 510006, China (e-mail: \mbox{\href{mailto:luteng@mail.sysu.edu.cn}{luteng@mail.sysu.edu.cn}}).}%
\thanks{Xuan~He and Xiaohu~Tang are with the Information Coding and Transmission Key Lab of Sichuan Province, Southwest Jiaotong University, Chengdu 611756, China (e-mail: \mbox{\href{mailto:xhe@swjtu.edu.cn}{xhe@swjtu.edu.cn}}, \mbox{\href{mailto:xhutang@swjtu.edu.cn}{xhutang@swjtu.edu.cn}}).}}
\begin{document}
\maketitle
\begin{abstract}
We investigate the probability of recovering a uniform message of $k$ symbols transmitted over a memoryless $q$-ary symmetric channel on a finite field.
The probability of each specified symbol error is positive and smaller than the probability of correct transmission.
For every encoder and blocklength, we bound the block success probability by a product with one factor for each coordinate degree of the decoder.
For a fixed channel and bounded degree, block success decays exponentially in $k$.
The binary case proves the classical exponential-decay conjecture of Bri\"et, Buhrman, Castro-Silva, and Neumann (ITCS 2024).
Reliable decoding requires maximum coordinate degree $\Omega(\ln k)$ at any rate. At every fixed positive rate below capacity, linear \mbox{encoders} paired with decoders of degree $O(\ln k)$ achieve vanishing maximal block error. Over the binary field, the minimum depth of two-input AND gates for reliable decoding at each such rate is $\log_2\ln k+O(1)$ when XOR gates are free.
The proof uses interpolation on the decoder graph and a weighted count of monomials.
\end{abstract}

\section{Introduction}\label{sec:intro}

Shannon's channel coding theorem~\cite{shannon} characterizes the rates at which communication can be reliable when the decoder has unrestricted computational resources. In a high-throughput receiver, a storage controller with a short read deadline, or a classical decoder in a fault-tolerant system, a decision must also be available within a prescribed time. Increasing the blocklength gives the encoder more room for redundancy. Whether the decoder can use that redundancy depends on the operations it can perform in the available circuit depth.

Consider the two tasks of forming a syndrome and deciding which error to correct. A syndrome coordinate of a linear code is a linear combination of received symbols and can involve the entire word. Affine combinations preserve an upper bound on algebraic degree, regardless of the number of terms. The decision based on the syndrome typically requires nonlinear operations. Over $\Fb$, a parity of any nonempty subset of the received bits has degree one, whereas a majority vote on three bits already has degree two, since it equals $y_1y_2+y_1y_3+y_2y_3$. This distinction matters even if the encoder is free to choose the code. On the symmetric channel investigated here, we show that the probability of recovering all $k$ symbols with an affine decoder is at most $a^k$, where $a$ is the probability of receiving a symbol correctly. Direct transmission attains it for $n\ge k$.

The role of nonlinearity is particularly clear in shallow Boolean circuits. In a bounded-fan-in circuit of constant depth, each output depends on a bounded number of inputs. With fan-in at most $B$ and depth $L$, its input set has size at most $B^L$. Under fixed positive symmetric noise, every pattern on this set has probability bounded away from zero for every message. Even a single uniform message bit therefore has an error probability bounded away from zero.

Adding unbounded-fan-in parity gates to $\mathrm{NC}^0$ gives $\NC$. Each output can now use global parities of all $n$ received bits, so the preceding locality argument no longer applies. A different restriction survives. Each Boolean gate on at most $B$ inputs multiplies the degree bound by at most $B$, whereas parity gates preserve it. Thus $L$ bounded-fan-in gates on a path allow degree at most $B^L$, irrespective of the number of parity gates. This observation leads us to investigate polynomial decoders $f=(f_1,\ldots,f_k):\F^n\to\F^k$ over any finite field. A bound on the reduced total degree of each $f_i$ limits nonlinear interactions while allowing all $n$ received symbols to enter every output. The Razborov--Smolensky method~\cite{razborov,smolensky} proves size lower bounds for shallow circuits with modular gates via the degree needed to approximate a fixed function such as majority. In noisy decoding, we may choose any blocklength $n$ and any encoder $E:\F^k\to\F^n$ to assist the low-degree decoder.

Let $U$ be uniform on $\F^k$. An arbitrary deterministic encoder $E:\F^k\to\F^n$ sends $E(U)$ through a memoryless $q$-ary symmetric channel. Each symbol is received correctly with probability $a$ and as each specified incorrect symbol with probability $b$, where $0<b<a$ and $a+(q-1)b=1$. We allow nonlinear and noninjective encoders and every blocklength $n\ge 1$, even if $n$ grows arbitrarily fast with $k$. Our performance measure is the block success probability $\PS=\Pr[f(Y)=U]$, where $Y$ denotes the received word.

We consider two complementary problems. Given bounds on the degrees of the coordinates or their products, we seek a bound on the decay of $\PS$ that holds uniformly over $E$ and $n$. Conversely, at each fixed rate $0<R<C$ below capacity, we seek the least growth of the maximum coordinate degree $D_k$ compatible with reliable decoding. We assume only $\PS\to1$ in the converse and require vanishing maximal block error in the construction. In the binary case we also quantify the depth of two-input AND gates and the number of gate--output dependencies when XOR operations are free.

Bri\"et, Buhrman, Castro-Silva, and Neumann investigated noisy decoding as a way to compare classical and quantum shallow circuits with parity gates~\cite{itcs,full,neumann}. They proved that the success probability of classical $\NC$ decoders tends to zero for arbitrary encoders and blocklengths~\cite[Thm.~1]{itcs} and conjectured exponential decay in $k$~\cite[Sec.~2.4]{itcs}. Their full paper establishes vanishing success for bounded-degree polynomial maps over prime fields and notes the extension to nonprime fields~\cite[Thm.~3.1]{full}. Neumann~\cite[Sec.~3.9]{neumann} further asks about a fixed number of additional unbounded-fan-in AND or OR gates and about decoders of growing degree.

The passage from vanishing to exponentially small success presents a difficulty even for fixed degree $d$. The quantitative argument of~\cite[Thm.~7.1]{full} associates a multilinear form with the $d$th differences of the decoder. Its analytic rank measures the bias of the form, while its partition rank controls the number of terms in a decomposition that reduces the degree. Converting the first rank bound into the second incurs a polylogarithmic loss in the exponent~\cite[Rem.~7.2 and Sec.~7.1]{full}. The linear comparison of Chen and Ye~\cite[Thm.~1.1]{cy} removes this loss over every finite field at the level of multilinear forms.

For each fixed prime field of characteristic greater than $d$, inserting this comparison into~\cite[Sec.~7.2]{full} gives exponential decay. The restriction on the characteristic enters when one recovers the homogeneous part of degree $d$. Evaluating the $d$th difference on the diagonal produces $d!$ times that part. Division by $d!$ fails in characteristic at most $d$, including the binary case for every $d\ge2$. Moreover, to handle growing degrees we need to know how the exponent depends on the individual degree bounds. A positive constant for each fixed $d$ alone gives no such estimate.

On the constructive side, Mazumdar, Chandar, and Wornell~\cite[Sec.~IV]{mcw} used independent linear codes of logarithmic blocklength to obtain update efficiency on binary channels. The same partition has a useful decoding property. Each decision is a function of the symbols in a single short block, even if the decision rule within that block is unrestricted. Interpolation thus bounds its degree in terms of the blocklength. To determine whether this degree is necessary, the converse must also cover decoders whose outputs use the entire received word.

We avoid differentiation and high-order Fourier analysis by interpolating directly on the decoder graph
\[
 \Gamma_f=\{(y,f(y)):y\in\F^n\}\subseteq\F^{n+k}.
\]%
At a received word $y$, success is possible only for the message $f(y)$. Its likelihood depends on the distance $m_y$ from $y$ to $E(f(y))$. The difficulty is that $f$ selects the codeword against which $y$ is compared. Bounding the success of each coordinate separately would leave the dependence among the $k$ decisions uncontrolled.

We construct an interpolating polynomial $Q_y(t)$ for each point of the graph. Global orders of the output symbols separate the fibers $f^{-1}(u)$. Within each fiber we order the input symbols with $E(u)_j$ first at coordinate $j$. This choice makes the evaluation matrix $(Q_y(y'))$ upper triangular with nonzero diagonal and assigns zero degree cost to a channel match. Linear independence then bounds the weighted degree count by $\A(x)^n$, the generating function of the reduced monomials. Averaging over the symbol orders at the value $s$ determined by $\A(s)=1/a$ turns the input weights into the exact likelihood ratios $(b/a)^{m_y}$. The output weights retain the degrees of products of the $f_i$. No step requires a rank comparison or division by $d!$, so the argument works in every characteristic.

The deterministic fiber partition is specific to the classical argument. In a quantum parity circuit, noncommuting operations followed by measurement generally give a distribution of outputs for each $y$. There is no corresponding deterministic assignment of a single message to $y$ before measurement. Indeed, the quantum Hadamard decoder in~\cite[Thm.~2]{itcs} can retain constant success under fixed binary symmetric noise.

For every prime power $q$ and all $k,n\ge1$, let $d_i$ bound $\deg f_i$ and let $c_*$ be the smallest admissible bound on the joint degrees, as defined in Section~\ref{sec:model}. With $c=c_*$, $\A(x)=1+x+\cdots+x^{q-1}$ and $Z_c(x)$ the generating function of these costs, Theorems~\ref{thm:joint} and~\ref{thm:main} give
\[
 \PS\le Z_c(s)^{-1}\le\prod_{i=1}^k\A(s^{d_i})^{-1}.
\]%
The product bound is attained when $r$ of the bounds are one, the rest are zero, and $n\ge r$. It is strict at every finite length if some $d_i\ge2$. Example~\ref{ex:shared} shows how shared variables can make the joint bound strictly stronger. In the binary case, for each fixed $D\ge2$ that is a power of two, repetition with majority decoding matches the $s^D$ order of the decay exponent as $s\to0$.

For a fixed positive probability of replacing the input by a uniform symbol, Corollary~\ref{cor:uniform} gives an exponent independent of $q$. For binary crossover probability $0<p<1/2$ and $s=p/(1-p)$, Corollary~\ref{cor:binary} gives $\PS\le(1+s^{B^L})^{-k}$, resolving the classical conjecture. Corollary~\ref{cor:list} extends the result to lists generated by a fixed family of maps and to $h=o(k)$ extra Boolean gates of arbitrary fan-in. Proposition~\ref{prop:full} extends both bounds to memoryless channels with finite input alphabet and full support on $\F$.

Reliability requires \mbox{$D_k\ln(1/s)-\ln k\to+\infty$} at any rate. Linear encoders paired with decoders of degree $O(\ln k)$ achieve vanishing maximal error at every fixed rate $0<R<C$. Hence the least possible order is $\Theta(\ln k)$. Over $\Fb$ with free XORs, the corresponding minimum AND depth is $\log_2\ln k+O(1)$, attainable with polynomial size. Proposition~\ref{prop:gates} shows that every reliable circuit sequence has $\Omega(k\ln k)$ pairs consisting of an AND gate and an output reachable from it.

Section~\ref{sec:model} proves the finite-length bounds. Section~\ref{sec:decay} derives their circuit and channel extensions. Sections~\ref{sec:threshold} and~\ref{sec:gates} analyze degree, AND depth, and gate sharing. The \hyperref[app:shift]{Appendix} gives a second proof by coordinate downshifts~\cite{mr,mesz}.

\section{A Finite-Length Product Bound}\label{sec:model}

Let $q$ be a prime power and $k,n\ge 1$.
A uniform message $U\in\F^k$ is encoded by an arbitrary deterministic map \mbox{$E:\F^k\to\F^n$}, possibly noninjective.
For each $u\in\F^k$ the received word $Y$ has distribution
\begin{equation}\label{eq:channel}
 \begin{aligned}
 \Pr[Y=y\mid U=u]&=\prod_{j=1}^n W(y_j\mid E(u)_j),\\
 W(v\mid w)&=\begin{cases}a,&v=w,\\ b,&v\ne w,\end{cases}
 \end{aligned}
\end{equation}
where $a+(q-1)b=1$ and \mbox{$0<b<a$}.
Here $b$ is the probability of a particular wrong symbol, so the total symbol error probability is $(q-1)b$.
Equivalently, $Y=E(U)+Z$ with independent, identically distributed noise coordinates independent of $U$, each having mass $a$ at zero and $b$ at each nonzero symbol.

Write $f=(f_1,\ldots,f_k):\F^n\to\F^k$ for the decoder and $\PS=\Pr[f(Y)=U]$ for its block success probability.
Every $\F$-valued function on $\F^n$ has a unique polynomial representative of degree at most $q-1$ in each variable.
Existence follows by interpolation, and uniqueness follows from the univariate root bound applied successively to the variables.
We use the total degree of this reduced representative and assign degree zero to all constants, including zero.
Reduction by $t_j^q=t_j$ never raises total degree.

To relate this degree to the channel law, define
\[
 \A(x)=\sum_{j=0}^{q-1}x^j,\qquad
 \B(x)=\frac{\A(x)-1}{q-1}.
\]
Choose \mbox{$0<s<1$} such that $\A(s)=1/a$.
The parameter $s$ exists uniquely because $1<1/a<q$ and $\A$ increases strictly on $[0,1]$.
In particular, $\B(s)=b/a$.
Logarithms without a base are natural.

For fixed $q,a,b,k$ and prescribed degree bounds on the $f_i$, we seek an upper bound on $\PS$ valid simultaneously for every $n\ge1$ and every encoder $E$. The following bound assigns a separate factor to each decision.

\begin{theorem}[Product bound]\phantomsection\label{thm:main}
Suppose $\deg f_i\le d_i$ for nonnegative integers $d_i$, and set $D=\max_i d_i$. Then
\begin{equation}\label{eq:main}
 \PS\le\prod_{i=1}^k\frac{1}{\A(s^{d_i})}
 \le \exp\bigl(-k\ln\A(s^D)\bigr).
\end{equation}
The first inequality is strict for all finite $k,n$ if some $d_i\ge2$.
\end{theorem}

A constant decision contributes $1/\A(1)=1/q$, the success probability of guessing, while a degree-one bound contributes $1/\A(s)=a$, the success probability of direct transmission.
If exactly $r$ bounds are one and the others are zero, the first bound is $a^rq^{-(k-r)}$.
When $n\ge r$, transmitting those $r$ symbols directly and guessing the others attains it.
At the fully random endpoint $a=b=1/q$, independence gives $\PS=q^{-k}$.
The strictness assertion concerns only \mbox{$0<b<a$}.

\subsection{Interpolation on the Decoder Graph}\label{sec:interp}

Let $m_y=d_H(y,E(f(y)))$ be the Hamming distance from $y$ to the codeword selected by the decoder. Since only $f(y)$ can be correct at $y$, we must bound $\PS=q^{-k}a^n\sum_y(b/a)^{m_y}$ without assuming independence of the output errors. The identity $a\A(s)=1$ suggests comparing this likelihood sum with the generating function $\A(x)^n$ of the reduced monomials. We first bound the weighted degree count for any $q^n$ linearly independent functions, then construct $q^n$ interpolating polynomials whose degrees track both joint output degrees and the mismatch count $m_y$.

\begin{lemma}[Weighted degree count]\phantomsection\label{lem:count}
Let $h_1,\ldots,h_{q^n}$ be nonnegative integers.
Suppose $q^n$ linearly independent functions on $\F^n$ have respective degrees at most $h_1,\ldots,h_{q^n}$.
For \mbox{$0<x<1$},
\begin{equation}\label{eq:count}
 \sum_j x^{h_j}\le\A(x)^n .
\end{equation}
Equality at one such $x$ implies equality as polynomials in $x$.
\end{lemma}
\begin{IEEEproof}
For every integer $m\ge0$, the functions with \mbox{$h_j\le m$} belong to the space spanned by the reduced monomials of degree at most $m$.
Writing $|\gamma|=\sum_j\gamma_j$, independence gives
\[
 \#\{j:h_j\le m\}\le \#\{\gamma\in\inds^n:|\gamma|\le m\}.
\]
Multiplying by $(1-x)x^m$ and summing over $m\ge0$ assigns weight $\sum_{m\ge h}(1-x)x^m=x^h$ to a cost $h$. The monomial weights sum to $\A(x)^n$ because each exponent ranges independently from $0$ to $q-1$. Since every multiplier is positive, equality in~\eqref{eq:count} forces equality at each threshold. The two degree distributions then coincide, proving the polynomial identity.
\end{IEEEproof}

To apply the lemma, we need to control the degree of a product of decoder outputs even when several factors involve the same received symbols. For \mbox{$\mathcal I=\inds^k$} and \mbox{$\nu\in\mathcal I$}, put $f^\nu=\prod_i f_i^{\nu_i}$, with zeroth powers equal to one. We call $c:\mathcal I\to\mathbb Z_{\ge0}$ an admissible joint degree cost if
\begin{equation}\label{eq:c}
 \begin{aligned}
 c(0)&=0,\qquad \deg f^\nu\le c(\nu),\\
 \nu\le\alpha&\ \Longrightarrow\ c(\nu)\le c(\alpha),
 \end{aligned}
\end{equation}
where the order is coordinatewise.
The generating function for these costs is
\[
 Z_c(x)=\sum_{\alpha\in\mathcal I}x^{c(\alpha)}.
\]
Monotonicity lets a single cost $c(\alpha)$ control every term in a polynomial expansion with output exponents bounded by $\alpha$.

\begin{theorem}[Joint degrees]\phantomsection\label{thm:joint}
For every $c$ satisfying \eqref{eq:c},
\begin{equation}\label{eq:joint}
 \PS\le Z_c(s)^{-1}.
\end{equation}
\end{theorem}
\begin{IEEEproof}
Our intermediate goal is to construct $q^n$ polynomials $Q_y$, indexed by $y\in\F^n$, whose evaluation matrix $(Q_y(y'))_{y,y'}$ is upper triangular with nonzero diagonal. We order words first by positions of the decoded symbols and then by positions of the received symbols relative to the selected codeword.

For each output coordinate $i$, fix a total order $\prec_i$ of $\F$ common to all received words. The global orders will let us compare different fibers of $f$. Once the fiber $f^{-1}(u)$ is fixed, all its words use the same input order $\prec_{u,j}$ at position $j$. For each $(u,j)\in\F^k\times\{1,\ldots,n\}$ we put $E(u)_j$ first in that order, so a match has position zero.

For a word $y$, set $u=f(y)$.
Write $\alpha_i(y)$ for the position of $u_i$ in $\prec_i$ and $\beta_j(y)$ for the position of $y_j$ in $\prec_{u,j}$.
Counting all positions from zero and treating only $t$ as variable, define
\begin{equation}\label{eq:Q}
 \begin{aligned}
 Q_y(t)={}&
 \prod_{i=1}^k\ \prod_{v\prec_i u_i}\bigl(f_i(t)-v\bigr)\\[-1pt]
 &{}\times\prod_{j=1}^n\ \prod_{v\prec_{u,j}y_j}(t_j-v).
 \end{aligned}
\end{equation}
An empty product equals one. The first line of~\eqref{eq:Q} expands into a linear combination of $f^\nu$ with $\nu\le\alpha(y)$, while the second contributes $|\beta(y)|$ linear factors. By~\eqref{eq:c}, reduction gives
\[
 \deg Q_y\le h_y:=c(\alpha(y))+|\beta(y)|.
\]

Sort both axes of the matrix $(Q_y(y'))_{y,y'}$ by the lexicographic key $(|\alpha(y)|,|\beta(y)|)$, breaking ties identically.
The diagonal entries are nonzero since no symbol precedes itself. If $Q_y(y')\ne0$, the first product in~\eqref{eq:Q} forces $\alpha_i(y')\ge\alpha_i(y)$ for all $i$. Equality of the sums $|\alpha(y')|$ and $|\alpha(y)|$ then forces equality in every coordinate, so $f(y')=f(y)$. Within this common fiber the input orders agree, and the second product forces $\beta_j(y')\ge\beta_j(y)$ for all $j$. Equality of the second sums likewise implies $y'=y$. Consequently every nonzero off-diagonal entry has a strictly larger column key than row key. The matrix is upper triangular and invertible.
Lemma~\ref{lem:count} gives $\sum_y x^{h_y}\le\A(x)^n$.

The remaining step is to recover the channel weights from $h_y$. Choose each output order uniformly and permute the noninitial elements of each input order uniformly, with all choices independent. For a fixed $y$, the vector $\alpha(y)$ is uniform on $\mathcal I$, giving $\E x^{c(\alpha(y))}=q^{-k}Z_c(x)$. Independently, a match contributes $x^0=1$ and a mismatch has a position uniform on $\{1,\ldots,q-1\}$, with mean weight $\B(x)$. The input orders are independent across $j$, so $\E x^{|\beta(y)|}=\B(x)^{m_y}$. Averaging~\eqref{eq:count} by linearity of expectation gives
\begin{equation}\label{eq:averaged}
 q^{-k}Z_c(x)\sum_y\B(x)^{m_y}\le\A(x)^n,\quad 0<x<1 .
\end{equation}
The same orders can affect many words, but only the expectation for each fixed word enters~\eqref{eq:averaged}. By the channel law~\eqref{eq:channel}, the contribution of $f(y)$ at $y$ gives
\begin{equation}\label{eq:success}
 \begin{aligned}
 \PS&=q^{-k}\sum_y\prod_j W(y_j\mid E(f(y))_j)\\
    &=q^{-k}a^n\sum_y(b/a)^{m_y}.
 \end{aligned}
\end{equation}
Setting $x=s$ in~\eqref{eq:averaged} and multiplying by $a^n$ identifies the left side as $Z_c(s)\PS$ by~\eqref{eq:success} and $\B(s)=b/a$. The right side is $(a\A(s))^n=1$, proving~\eqref{eq:joint}.
\end{IEEEproof}

\subsection{Strictness, Shared Variables, and Low Noise}\label{sec:sharp}

The separate coordinate bounds give an additive cost. Its factorization yields the product in~\eqref{eq:main}, and the equality condition in Lemma~\ref{lem:count} determines when that product can be attained.

\begin{IEEEproof}[Proof of Theorem~\ref{thm:main}]
Take $c(\alpha)=\sum_i d_i\alpha_i$ in Theorem~\ref{thm:joint}.
This cost is admissible since multiplication adds degree bounds and reduction cannot increase them.
Then $Z_c(x)=\prod_i\A(x^{d_i})$, and $s^{d_i}\ge s^D$ proves the second inequality.

If the product bound were attained, \eqref{eq:averaged} would be an equality at $s$.
Every admissible choice of orders has positive probability, and every deficit before averaging is nonnegative.
Thus each choice would give equality in Lemma~\ref{lem:count} at $s$ and hence at every $x\in(0,1)$.
Averaging again gives the real polynomial identity
\[
 \left(\prod_i\A(x^{d_i})\right)\sum_y\B(x)^{m_y}=q^k\A(x)^n.
\]
If $d_i\ge2$, take a primitive $(qd_i)$th root of unity $\zeta$ in $\mathbb C$.
Then $\zeta^{d_i}$ has order $q$, so $\A(\zeta^{d_i})=0$.
Since $\zeta$ has order greater than $q$, $\A(\zeta)\ne0$. Evaluating the identity at $\zeta$ therefore gives zero on the left and a nonzero value on the right, a contradiction.
\end{IEEEproof}

For fixed $f$, the smallest admissible cost in~\eqref{eq:c} is
\[
 c_*(\alpha)=\max_{\nu\le\alpha}\deg f^\nu.
\]
Every admissible cost dominates $c_*$, which is itself monotone. Since $0<s<1$, $c_*$ maximizes $Z_c(s)$ and gives the strongest bound in~\eqref{eq:joint}. The maximum over lower exponents is essential. For example, take the binary decoder $f(y)=(0,y)$ and $E(u_1,u_2)=u_2$. Although $\deg f_2=1$, the product $f_1f_2$ vanishes. Using the raw degrees of $1,f_1,f_2,f_1f_2$ would give $Z(s)=3+s$, yet guessing the first bit and transmitting the second succeeds with probability $1/[2(1+s)]>1/(3+s)$. Taking the maximum restores $c_*(1,1)=1$ and the correct denominator $2+2s$.

\begin{example}[Two balanced quadratic outputs]\phantomsection\label{ex:shared}
On $\F^5$, take $f_1(y)=y_1y_2+y_4$ and $f_2(y)=y_1y_3+y_5$.
For each choice of $(y_1,y_2,y_3)$ and target pair, the last two symbols are uniquely determined. Hence every pair has $q^3$ preimages. Every nonzero linear combination retains a quadratic term, but both quadratics involve $y_1$. This shared variable allows the cost
\[
 c(i,j)=i+j+\min\{q-1,i+j\},\quad 0\le i,j\le q-1.
\]
In each term of $f_1^if_2^j$, the four variables other than $y_1$ have total degree at most $i+j$, and the reduced power of $y_1$ is at most $\min\{q-1,i+j\}$.
Thus $c$ satisfies~\eqref{eq:c} and is at most $2(i+j)$, strictly so for $i+j\ge q$. Each strict decrease in cost increases $Z_c(s)$ for $0<s<1$. When $q=2$, the costs are $0,2,2,3$, so Theorem~\ref{thm:joint} gives
\[
 \PS\le\frac{1}{1+2s^2+s^3}<\frac{1}{1+2s^2+s^4},
\]%
where the last fraction is the bound of Theorem~\ref{thm:main}.
\end{example}

\begin{remark}[Binary majority]\phantomsection\label{rem:noise}
Let $D=2^r$ with $r\ge1$. On $2D-1$ repetitions the elementary symmetric polynomial satisfies $e_D(y)=\tbinom{w}{D}\bmod 2=\mathbf 1_{\{w\ge D\}}$ at weight $w$ by Lucas's theorem. Majority fails on $D$ or more flips. As $s=p/(1-p)\to0$, the error for either bit and $-k^{-1}\ln\PS$ for $k$ independent blocks equal $\tbinom{2D-1}{D}s^D+O(s^{D+1})$, matching the order of Theorem~\ref{thm:main}'s exponent $s^D+O(s^{2D})$.
\end{remark}

Both bounds hold at every finite length. We next extract a field-uniform exponent and examine how lists, extra circuit gates, and changes in the channel law affect it.

\section{Exponential Decay and Shallow Circuits}\label{sec:decay}

The exponent $\ln\A(s^D)$ in~\eqref{eq:main} depends on the field through both $\A$ and $s$. We first obtain a common lower bound on this exponent under a fixed noise model and then specialize to classical $\NC$ circuits. Two reductions extend the result further. A union bound handles lists and additional gates, while a stochastic decomposition isolates symmetric noise in a channel with full support.

\begin{corollary}\phantomsection\label{cor:uniform}
Let $a=\rho+(1-\rho)/q$ and $b=(1-\rho)/q$ with \mbox{$0\le\rho<1$}.
For every prime power $q$ and common degree bound $D$,
\[
 \PS\le\left[1+\left(\frac{1-\rho}{2}\right)^D\right]^{-k}.
\]
\end{corollary}
\begin{IEEEproof}
For $\rho>0$, comparing $\A(s)$ with the infinite geometric series gives $1/a=\A(s)\le1/(1-s)$, whence
\[
 s\ge1-a=(1-\rho)(1-1/q)\ge(1-\rho)/2.
\]
Substituting this into $\A(s^D)\ge1+s^D$ proves the claim by~\eqref{eq:main}. At $\rho=0$ the exact value $\PS=q^{-k}$ suffices.
\end{IEEEproof}

For binary circuits the exact parameter $s$ is available in closed form. The number of bounded-fan-in gates along a path controls the degree even when the circuit forms arbitrarily many global parities.

\begin{corollary}[Classical exponential-decay conjecture]\phantomsection\label{cor:binary}
Let $q=2$, and let the crossover probability be \mbox{$0<p<1/2$}.
Put $s=p/(1-p)$.
Suppose the decoder uses affine gates of arbitrary fan-in and Boolean gates of fan-in at most $B\ge1$, with at most $L$ gates of the latter type on any path. Then
\begin{equation}\label{eq:circ}
 \PS\le (1+s^{B^L})^{-k}.
\end{equation}
For fixed $p,B,L$, the largest block success probability over all encoders and such decoders is $\exp(-\Theta(k))$, uniformly in $n$.
\end{corollary}
\begin{IEEEproof}
An affine gate preserves the maximum input degree bound.
A Boolean function of $B$ inputs has a multilinear representation of degree at most $B$, so substitution increases the bound by a factor of at most $B$.
Induction along each path gives $D\le B^L$, and Theorem~\ref{thm:main} with $A_2(x)=1+x$ yields~\eqref{eq:circ}. The constant decoder that guesses one fixed message succeeds with probability $2^{-k}$, giving the other exponential bound.
\end{IEEEproof}

For the noise parameter of \cite[Thm.~1]{itcs}, $p=(1-\rho)/2$.
Every classical $\NC$ family has fixed $B,L$, so~\eqref{eq:circ}, together with the value $2^{-k}$ at $\rho=0$, proves the conjecture in~\cite[Sec.~2.4]{itcs}. Conditioning on independent circuit randomness and then averaging preserves the bound.

An extra gate of unrestricted fan-in can destroy the degree bound. Its single output bit, however, gives only two possible values to the rest of the circuit. This observation reduces decoding with a few such gates to decoding with a list.

\begin{corollary}[Lists and additional gates]\phantomsection\label{cor:list}
Let $\mathcal L(y)$ be a subset of the values at $y$ of a fixed family of $M$ maps from $\F^n$ to $\F^k$, each of coordinate degrees at most $D$. Then
\begin{equation}\label{eq:list}
 \Pr[U\in\mathcal L(Y)]\le\min\{1,M\A(s^D)^{-k}\}.
\end{equation}
In the binary setting of Corollary~\ref{cor:binary}, allow $h$ additional single-output Boolean gates of arbitrary function and fan-in. Suppose that replacing them by constants leaves a circuit satisfying the same $B,L$ restrictions for every setting. Then
\[
 \PS\le \min\{1,2^h(1+s^{B^L})^{-k}\}.
\]
For fixed $p,B,L$, this bound decays exponentially in $k$ whenever $h=o(k)$.
\end{corollary}
\begin{IEEEproof}
If $U\in\mathcal L(Y)$, at least one of the $M$ maps is correct. Applying Theorem~\ref{thm:main} to each map and taking a union bound proves~\eqref{eq:list}. The candidates can share computations, and the decoder may discard candidates after observing $Y$.

For the circuit assertion, replacing the $h$ extra gates by constants gives a fixed family of at most $2^h$ maps. For each $y$, select the setting equal to the actual values of the extra gates on $y$. The gate values agree by induction in topological order. Each replaced gate has the prescribed value, and every other gate has the same inputs as in the original circuit. Thus one candidate reproduces the original decision on $y$. Each candidate has degree at most $B^L$, so~\eqref{eq:list} applies. Since $h\ln 2=o(k)$ while $k\ln(1+s^{B^L})$ grows linearly, the extra factor preserves exponential decay.
\end{IEEEproof}

This covers the fixed number of unbounded-fan-in AND or OR gates considered in~\cite[Sec.~3.9]{neumann} and allows their total number to grow sublinearly in $k$. The next extension uses the freedom to choose the encoder. We can absorb a first stochastic channel into a random choice of encoder if the last channel is symmetric.

\begin{proposition}[Channels with full support]\phantomsection\label{prop:full}
Consider a memoryless channel \mbox{$W:\mathcal X\to\F$} with finite input alphabet $\mathcal X$ and $\delta=\min_{x,y}W(y\mid x)>0$. For every deterministic encoder $E:\F^k\to\mathcal X^n$ and decoder $f:\F^n\to\F^k$, Theorems~\ref{thm:joint} and~\ref{thm:main} apply with $a=1-(q-1)\delta$ and $b=\delta$ when $\delta<1/q$. If $\delta=1/q$, then $\PS=q^{-k}$.
\end{proposition}
\begin{IEEEproof}
At $\delta=1/q$ each row of $W$ is uniform. Otherwise $1-q\delta>0$, and we factor $W=VQ$ by setting
\[
 \begin{aligned}
 V(z\mid x)&=\frac{W(z\mid x)-\delta}{1-q\delta},\\
 Q(y\mid z)&=(1-q\delta)\mathbf 1_{\{y=z\}}+\delta .
 \end{aligned}
\]
Subtracting $\delta$ from each entry of a row leaves nonnegative entries summing to $1-q\delta$, so $V$ is stochastic. Since $Q$ has the stated symmetric parameters,
\[
 \sum_z V(z\mid x)Q(y\mid z)
 =(1-q\delta)V(y\mid x)+\delta=W(y\mid x).
\]
Independently of $U$, draw an intermediate word for every message according to the product channel $V$ applied to its codeword.
Given this table, the intermediate encoder is deterministic and $U$ remains uniform.
The decoder and its degree bounds are unchanged. Applying both theorems to $Q$ conditionally on the table and averaging proves the result, including strictness in~\eqref{eq:main} when some $d_i\ge2$.
\end{IEEEproof}

For fixed noise, no choice of blocklength can prevent exponential decay at bounded degree. When the degree grows with $k$, the individual factors in~\eqref{eq:main} determine how quickly it must grow before reliability becomes possible.

\section{The Degree Required for Reliable Decoding}\label{sec:threshold}

To identify the least degree growth compatible with reliability, we first extract a necessary condition on $\sum_i s^{d_i}$ that holds at every rate. For achievability, we need linear codes at any fixed rate below capacity whose decoding decisions each depend on only $O(\ln k)$ received symbols.

Return to \eqref{eq:channel} and fix $q,a,b$.
Let $r=(q-1)b$ denote the total symbol error probability.
Define
\[
 H_q(t)=\frac{-t\ln t-(1-t)\ln(1-t)+t\ln(q-1)}{\ln q},
\]
and put \mbox{$C=1-H_q(r)$}. This is the channel capacity in $q$-ary symbols per use, since the conditional entropy is $H_q(r)$ and a uniform input attains the largest output entropy, one.

\begin{theorem}[Logarithmic degree]\phantomsection\label{thm:threshold}
Write $d_i=\deg f_i$ and $D_k=\max_i d_i$.
Every sequence with $\PS\to1$ satisfies
\begin{equation}\label{eq:need}
 \begin{aligned}
 \sum_{i=1}^k s^{d_i}&\longrightarrow0,\\
 D_k\ln(1/s)-\ln k&\longrightarrow+\infty .
 \end{aligned}
\end{equation}
Conversely, fix \mbox{$0<R<C$} and any integer sequence $n_k$ with $k/n_k\to R$.
There are linear encoders of length $n_k$ and decoders with $D_k=O(\ln k)$ such that
\[
 \max_{u\in\F^k}\Pr[f(Y)\ne u\mid U=u]\longrightarrow0 .
\]
Thus the optimal order of the maximum coordinate degree at each such rate is $\Theta(\ln k)$.
\end{theorem}

\begin{IEEEproof}
\emph{Necessity.}
Theorem~\ref{thm:main} and $\ln(1+t)\ge t/2$ on $[0,1]$ yield
\begin{equation}\label{eq:lower}
 \begin{aligned}
 -\ln\PS&\ge\sum_i\ln\A(s^{d_i})\\
 &\ge\tfrac12\sum_i s^{d_i}\ge\tfrac{k}{2}s^{D_k}.
 \end{aligned}
\end{equation}
If $\PS\to1$, both $\sum_i s^{d_i}$ and $k s^{D_k}$ tend to zero.
Taking the negative logarithm of $k s^{D_k}$ gives the second limit in~\eqref{eq:need}. No rate assumption enters~\eqref{eq:lower}.

\emph{Choice of parameters.}
To meet the rate, error, and degree requirements simultaneously, we first choose a short code of rate above $R$ with an error bound that holds for every message. Its error exponent determines how long each block must be to make the sum of the block error probabilities vanish. Keeping this length logarithmic will also control the degree of every decision.

\emph{A short linear code.}
Since $R<1-H_q(r)$, continuity allows us to choose a decoding threshold $r<\tau<1-1/q$ and then a rate $R<R'<1-H_q(\tau)$. The first choice makes excess noise unlikely, and the second leaves room to exclude competing codewords. Their common exponent can be taken as
\[
 \begin{aligned}
 c_0&=\min\{\DKL(\tau\Vert r),\,[1-H_q(\tau)-R']\ln q\}>0,\\
 \DKL(\tau\Vert r)&=\tau\ln\frac{\tau}{r}
       +(1-\tau)\ln\frac{1-\tau}{1-r}.
 \end{aligned}
\]
For a large integer $\ell$, put $m=\lfloor R'\ell\rfloor$ and $t=\lfloor\tau\ell\rfloor$.
Choose $G\in\F^{m\times\ell}$ with independent uniform entries and encode the row vector $w$ as $wG$. The decoder returns the unique message whose codeword lies within Hamming distance $t$ of the received word, or a fixed message in the absence of a unique choice.

For fixed $G$, a competitor to $w$ has the form $w+v$ with $v\ne0$. Subtracting $wG$ from both the received word and each candidate shows that every message is decoded correctly outside the same noise event
\[
 \begin{aligned}
 \mathcal B_G={}&\{\wt(Z^\ell)>t\}\\
 &{}\cup\{\exists v\in\F^m\setminus\{0\}:\wt(Z^\ell-vG)\le t\}.
 \end{aligned}
\]
For fixed nonzero $v$, the vector $vG$ is uniform on $\F^\ell$ and independent of $Z^\ell$.
The binomial Chernoff bound controls the first event. For the second, a union bound over the $q^m-1$ competitors gives
\begin{equation}\label{eq:good}
 \begin{aligned}
 \E_G\Pr_Z(\mathcal B_G)
 &\le e^{-\ell\DKL(\tau\Vert r)}\\
 &\quad +(q^m-1)q^{-\ell}\sum_{j=0}^{t}\binom{\ell}{j}(q-1)^j\\
 &\le e^{-\ell\DKL(\tau\Vert r)}
             +q^{-\ell[1-H_q(\tau)-R']}\\
 &\le 2e^{-c_0\ell}.
 \end{aligned}
\end{equation}
For the volume estimate in~\eqref{eq:good}, symmetric noise of total error probability $\tau$ assigns each word of weight at most $t$ probability at least $q^{-\ell H_q(\tau)}$, since $\tau/(q-1)<1-\tau$. The number of such words is therefore at most $q^{\ell H_q(\tau)}$.

Averaging in~\eqref{eq:good} gives one deterministic $G$ for which $\Pr_Z(\mathcal B_G)\le2e^{-c_0\ell}$ simultaneously for every transmitted message. Once the bound is below one, $G$ must have full row rank. Otherwise $vG=0$ for some $v\ne0$, making the second event certain whenever the first fails.

\emph{Assembling the blocks.}
For any constant $K>1/c_0$, take \mbox{$\ell=\lceil K\ln k\rceil$} and $J=\lceil k/m\rceil$. Split the message into $J$ blocks of $m$ symbols, padding the last with zeros if needed. Encode each block with the same $G$, decode separately, and remove the padding. Because the short-code bound holds for each padded message and $J\le k$ for large $k$, the maximal block error of the full code is at most
\[
 2J e^{-c_0\ell}\le 2k^{1-c_0K}=o(1).
\]
Since $J\ell=k/R'+O(k/\ell+\ell)$ and $R'>R$, we have $J\ell\le n_k$ for all sufficiently large $k$.
Appending $n_k-J\ell$ zero symbols and ignoring them at the decoder gives the prescribed length $n_k$ and preserves linearity.

\emph{Degree of each decision.}
Each output is a function of at most $\ell$ received symbols. Lagrange interpolation writes any such function $g:\F^\ell\to\F$ as
\[
 g(y)=\sum_{z\in\F^\ell} g(z)\prod_{j=1}^\ell \bigl(1-(y_j-z_j)^{q-1}\bigr).
\]
The product is the indicator of $y=z$ and has degree at most $(q-1)\ell$. Consequently $D_k\le(q-1)\ell=O(\ln k)$.
\end{IEEEproof}

Over $\Fb$, multiplication is a two-input AND and addition is an XOR. The logarithmic degree requirement therefore has a direct interpretation in terms of circuit depth when affine operations are free.

\section{Binary Circuits and the Cost of Nonlinear Operations}\label{sec:gates}

Assume $0<p<1/2$ is fixed and $s=p/(1-p)$.
We allow constants, free XOR gates of arbitrary fan-in, and two-input AND gates. We measure nonlinear computation in two ways. The AND depth is the largest number of AND gates on a directed path, with no restriction on circuit size. To measure how intermediate results are shared, we also count pairs consisting of an AND gate and an output that it can reach. The maximum coordinate degree determines the minimum possible AND depth for a given decoder. The degrees of the outputs and their products constrain the dependency count.

\begin{corollary}[AND depth]\phantomsection\label{cor:and}
Fix \mbox{$0<R<1-H_2(p)$}. At rate $R$, every reliable sequence has AND depth at least \mbox{$\log_2\ln k-O(1)$}, and some reliable sequence has AND depth at most \mbox{$\log_2\ln k+O(1)$}.
\end{corollary}
\begin{IEEEproof}
For a fixed Boolean decoder of maximum degree $D$, its minimum AND depth equals $\lceil\log_2\max\{1,D\}\rceil$.
The lower bound follows because every AND layer at most doubles the current degree bound, so depth $L$ implies $D\le2^L$. For the reverse inequality, compute all monomials in the multilinear representations in parallel, using a balanced AND tree for each monomial. An XOR at each output then sums the required terms. Applying Theorem~\ref{thm:threshold} gives the two depth bounds.
\end{IEEEproof}

The construction uses only $\ell=O(\ln k)$ variables per output.
Even a direct expansion uses at most $2^\ell$ monomials per output and at most $\ell-1$ AND gates per nonconstant monomial. The resulting circuit has polynomial size, and counting the final unbounded-fan-in XORs adds at most one layer.

Depth alone does not distinguish a gate used by many decisions from separate copies of that gate. To track this distinction, we bound the degree that can reach a given set of outputs through their distinct AND ancestors.

\begin{proposition}[Gate dependencies]\phantomsection\label{prop:gates}
Let $\mathcal G_i$ be the set of AND gates with a directed path to output $i$, and put $g_i=|\mathcal G_i|$.
Every reliable sequence satisfies
\[
 \left(1+\frac1k\sum_i g_i\right)\ln(1/s)-\ln k\longrightarrow+\infty .
\]
Thus the number of gate--output ancestor pairs satisfies \mbox{$\sum_i g_i=\Omega(k\ln k)$}.
In particular, without AND sharing the total AND count is $\Omega(k\ln k)$.
If the circuit contains $O(k)$ distinct AND gates, each such gate is an ancestor of $\Omega(\ln k)$ outputs on average.
\end{proposition}
\begin{IEEEproof}
Fix $T\subseteq\{1,\ldots,k\}$ and temporarily replace each AND output by a distinct Boolean variable. Only XORs and constants remain between these variables and the decoder outputs, so every $f_i$ is affine in the enlarged set of variables. The product $\prod_{i\in T}f_i$ therefore starts with degree at most $|T|$.

Eliminate the temporary variables in reverse topological order. At each step the inputs to the corresponding AND gate are affine forms in the received symbols and the remaining earlier variables. Substitution replaces one variable by their product. Since we reduce to multilinear form after every step, a monomial contains that variable at most once. Its degree can therefore increase by at most one. Only gates in the union of the ancestor sets need to be eliminated, each once, which gives
\begin{equation}\label{eq:shared}
 \deg\prod_{i\in T}f_i\le |T|+\left|\bigcup_{i\in T}\mathcal G_i\right|.
\end{equation}

For a singleton,~\eqref{eq:shared} gives $d_i\le1+g_i$. Since $s<1$,~\eqref{eq:lower} implies $\sum_i s^{1+g_i}\to0$. Convexity of $t\mapsto s^t$ gives
\[
 k s^{1+\sum_i g_i/k}\le\sum_i s^{1+g_i}\longrightarrow0.
\]%
Taking negative logarithms proves the claimed limit. Each gate contributes to $\sum_i g_i$ once for every output it reaches, giving both counting consequences.
\end{IEEEproof}

For general $T$, identify $T$ with its binary indicator vector. The right side of~\eqref{eq:shared} vanishes at the empty set and is monotone under inclusion, so it defines an admissible cost in Theorem~\ref{thm:joint}. A gate shared among several outputs in $T$ contributes only once to this joint cost.

\section{Conclusion}\label{sec:conclusion}

For a fixed $q$-ary symmetric channel with $0<b<a$, our product bound shows that the block success probability of bounded-degree decoders decays exponentially in $k$, uniformly over all encoders and blocklengths.
This proves the exponential-decay conjecture for classical $\NC$ decoders~\cite{itcs}.
Reliable decoding requires maximum coordinate degree $\Omega(\ln k)$ at any rate, and degree $O(\ln k)$ suffices at every fixed rate $0<R<C$.
For binary circuits with free XOR gates, the minimum depth of two-input AND gates at these rates is $\log_2\ln k+O(1)$.

\appendix[A Second Proof by Coordinate Downshifts]\label{app:shift}

Both proofs of Theorem~\ref{thm:joint} use the decoder graph
\[
 \Gamma_f=\{(y,f(y)):y\in\F^n\}\subseteq\F^{n+k}
\]
and apply Lemma~\ref{lem:count} to $q^n$ independent functions with degree bounds $|\beta|+c(\alpha)$. Section~\ref{sec:interp} obtains independence by triangular interpolation within and across fibers, then recovers channel likelihoods by averaging over orders. Here we use deterministic coordinate downshifts to obtain a basis of standard monomials~\cite[Prop.~1.6]{mr}, \cite[Thm.~2]{mesz}. At each shift we replace a channel or message weight by a nonincreasing sequence whose initial sums ensure that the total mass cannot decrease.

\emph{A basis on a finite point set.}
Fix an order of the coordinates of a finite field grid and a subset of its points. On each line parallel to the first coordinate, replace the $m$ symbols present by the integer labels $0,\ldots,m-1$, keeping all other coordinates fixed. Process each remaining coordinate once in the same way. We show directly over an arbitrary field that the final label vectors, interpreted as exponents, index monomials forming a basis of functions on the original point set.

Induct on the number of coordinates. In dimension zero the empty set has the empty basis, and a single point has the constant basis function one. Let $V_t$ consist of the tuples of remaining coordinates whose original first-coordinate lines contained at least $t+1$ points. The first shift puts label $t$ exactly above $V_t$, and all subsequent shifts act separately within each such layer. Hence, by induction, the remaining exponents at label $t$ index a basis on $V_t$.

Suppose there were a nontrivial linear relation among the resulting monomials on the original point set. Group its terms by their first exponent and choose the largest $t$ whose group has a nonzero coefficient. Fixing a tuple in $V_t$ gives a univariate polynomial of degree at most $t$ that vanishes at $t+1$ or more distinct field elements. Its coefficient of degree $t$ must vanish at that tuple and hence throughout $V_t$. Independence on $V_t$ forces every coefficient in the chosen group to vanish, a contradiction. Each shift preserves cardinality, so the independent monomials form a basis.

\emph{Channel weights.}
Give each point $(y,u)$ of $\Gamma_f$ the weight $q^{-k}\prod_j W(y_j\mid E(u)_j)$. The total mass is $\PS$ by~\eqref{eq:success}. Shift the received coordinates first, replacing the factor for coordinate $j$ by $s^t/\A(s)$ at label $t$. The message is fixed along the current line, so all other factors are constant there.

Before multiplication by these factors, any $m\ge1$ symbols on the line have old mass at most $a+(m-1)b$. The new sequence starts at $s^0/\A(s)=1/\A(s)=a$. Its remaining $q-1$ terms are nonincreasing and sum to $1-a=(q-1)b$, so their mean is $b$. The first $m-1$ of them therefore sum to at least $(m-1)b$, including the empty sum when $m=1$. Thus
\[
 \sum_{t=0}^{m-1}\frac{s^t}{\A(s)}\ge a+(m-1)b.
\]%
Restoring the other factors and summing over the lines proves that no received-coordinate shift decreases the total mass.

\emph{Message weights.}
After these shifts the channel factors depend only on the received labels. To replace the uniform message factors, let \mbox{$\mu(\alpha)=s^{c(\alpha)}/Z_c(s)$} be a distribution on $\mathcal I$. Shift the message coordinates in order, replacing the factor $1/q$ at step $i$ by
\[
 \mu(\alpha_i=t\mid\alpha_1,\ldots,\alpha_{i-1}).
\]%
For each fixed prefix,~\eqref{eq:c} implies that $s^{c(\alpha)}$ is nonincreasing in $t$ for every fixed suffix. Summing over suffixes and dividing by the positive mass of the prefix preserves that order. Hence the first $m$ conditional probabilities sum to at least $m/q$. Earlier factors depend only on the prefix, and later factors are still uniform. All other factors are therefore constant on the line, so this shift also preserves or increases total mass. By the chain rule the conditional factors multiply to $\mu(\alpha)$.

Let $S$ denote the final set, with received exponents $\beta$ and message exponents $\alpha$.
The map $y\mapsto(y,f(y))$ is a bijection onto $\Gamma_f$, so the basis property makes the $q^n$ functions $y^\beta f(y)^\alpha$, $(\beta,\alpha)\in S$, independent on $\F^n$. Their degrees are bounded by $|\beta|+c(\alpha)$. Comparing the initial and final masses and then applying Lemma~\ref{lem:count} yields
\[
 \PS\le\frac{\sum_{(\beta,\alpha)\in S}s^{|\beta|+c(\alpha)}}{\A(s)^n Z_c(s)}
 \le \frac{1}{Z_c(s)}.
\]
The last step uses~\eqref{eq:count} at $x=s$, proving~\eqref{eq:joint}.\hfill\IEEEQED

\ifCLASSOPTIONtwocolumn\newpage\fi

\end{document}